\documentclass[amsmath,twocolumn,showpacs,aps,prb]{revtex4-2}
\usepackage{bm}
\usepackage{graphicx}
\usepackage{subfigure}
\newcommand{\bq}{\begin{equation}}
\newcommand{\ee}{\end{equation}}
\begin{document}

\title{Electric flux penetration into and out of conductors}

\author{E. G. Mishchenko}
\affiliation{Department of Physics and Astronomy, University of Utah, Salt Lake City, UT 84112, USA}
\affiliation{Lowenstein Sandler LLP, Centerville, UT 84014, USA}

\begin{abstract}
A perfect conductor is an idealization in which electric field lines terminate at a surface of the conductor. Realistic conductors are characterized by a non-zero screening length that determines the depth of penetration of electric fields into the conductor. We study the  behavior of the electric flux generated by charges placed inside an imperfect conductor. Contrary to na\"ive expectations, we show that a finite amount of charge produces zero net flux through the surface of the conductor regardless of the value of the screening length: field lines exiting some regions of the surface re-enter the conductor through other regions. 
\end{abstract}

 \maketitle

\section{Introduction}

As is well-known from electrostatics \cite{Griffiths}, perfect  conductors expel electric fields from their volume: electric charges induced on the surface of an ideal conductor intercept electric field lines. Of course, as all idealizations in physics, this is true only approximately, and poor conductors may intercept electric flux quite poorly. In reality, a static electric field penetrates into conductors up to a screening length $\lambda$,  phenomenon first addressed by Debye and H\"uckel \cite{DH}.

Electrostatic boundary-value problems involving charged surfaces, screened media, and finite screening lengths have been studied extensively in the contexts of membranes, colloids, electrolytes, and imperfect metallic interfaces \cite{A,MAP,AAD,MMT,KCN,TTN}. In particular, the electrostatics of charged membranes has been treated within the Poisson–Boltzmann framework \cite{A,MAP}, electrostatic properties of patchy and heterogeneous surfaces have been analyzed in connection with nonuniform ionic distributions and surface forces \cite{AAD}, the potential of charges near interfaces between screened media has been studied in layered electrolyte systems \cite{MMT}, and finite electronic screening at imperfect metals has been discussed in the context of Thomas–Fermi substrates \cite{KCN}. More recently, electric double-layer effects at solid electrolyte interfaces have also attracted attention in broader applied settings \cite{TTN}. 

In the present work, we consider a complementary and more basic question from a purely electrostatic point of view: what net electric flux emerges from a screened conductor when a charge is placed inside it? As shown in this paper, a finite charge placed inside an imperfect conductor produces no net flux through its surface, even though the external field is locally nonzero.
      
The Poisson equation for the electrostatic potential $\varphi$ created by charge density $\rho$,
\begin{equation}
\label{self-consistent Poisson equation}
\nabla^2 \varphi =-\frac{\rho}{\varepsilon} -\frac{1}{\varepsilon} \sum_\alpha q_\alpha n_\alpha,
\end{equation}
acquires the additional term that accounts for position-dependent concentrations $n_\alpha$   of charges $q_\alpha$ (e.g., electrons and ions in metals, ions of multiple types in electrolytes and other classical plasma, etc.), with the dielectric permittivity $\varepsilon$ accounting for polarization of bound or neutral particles (e.g., bound charges, neutral atoms, etc.) These local concentrations are, in turn, determined by the same potential $\varphi$. In thermodynamic equilibrium, the electrochemical potential $\zeta_\alpha$ of particles of type $\alpha$ is spatially constant. The electrochemical potential consists of the chemical potential $\mu_\alpha$ and potential energy, $\zeta_\alpha =\mu_\alpha +q_\alpha \varphi$. The chemical potential $\mu_\alpha$ represents the change in the kinetic energy of the system when a particle of type $\alpha$ is added to it \cite{kinetic}. The electrochemical potential $\zeta_\alpha$ represents the corresponding change in the total  energy of the system. In imperfect conductors, spatial variation of the electrostatic potential $\varphi$ is compensated by a corresponding variation of the chemical potential $\mu_\alpha$, and hence of the carrier density. The electric field $-\nabla \varphi$, therefore, does not have to vanish inside the conductor, even though the electric current is absent. More specifically, in equilibrium, the distribution function of particles of type $\alpha$ depends on the difference $\zeta_\alpha -\mathcal{E}$ of the electrochemical potential of the particles and their total energy $\mathcal{E}$. The total energy is the sum of the kinetic energy $E_k$ and the electrostatic energy, ${\mathcal E}=E_k+q\varphi_\alpha$. Accordingly, the presence of the electrostatic potential changes the local concentration of the particles as, $n_\alpha (\zeta_\alpha) \to n_\alpha (\zeta_\alpha-q_\alpha \varphi)$. The linear Debye-H\"uckel theory \cite{LLV} approximates this change to the linear, in the potential, term: $n_\alpha (\zeta_\alpha - q_\alpha \varphi) \approx n_\alpha -q_\alpha \varphi \, \partial n_\alpha/\partial \zeta_\alpha$. As a result, Eq.~(\ref{self-consistent Poisson equation}) becomes
\begin{equation}
\label{self-consistent Poisson equation linear}
\nabla^2 \varphi -\kappa ^2 \varphi=-\frac{\rho}{\varepsilon},\hspace{0.5cm} \kappa^2 =\frac{1}{\varepsilon} \sum_\alpha q^2_\alpha\frac{\partial n_\alpha}{\partial \zeta_\alpha},
\end{equation}
with the screening parameter $\kappa\equiv 1/\lambda$ having the dimension of inverse length. It depends on the specific system and its statistics (and is different in degenerate and non-degenerate systems). The derivative $\partial n_\alpha/\partial\zeta_\alpha$ is the thermodynamic response of the carrier density to a change of the chemical potential. 

The presence of the additional term in Eq.~(\ref{self-consistent Poisson equation linear}) results in the exponential decay of the electric field into the bulk of an imperfect conductor. For example, suppose that a uniform electric field $E_0$ is created by a sheet charge $\sigma =\varepsilon_0 E_0$ placed  outside the conductor (in free space) at distance $d$ from its surface. The electric field then behaves as
\begin{equation}
\label{field near metal surface}
E(z) =  \left\{ \begin{array}{ll} E_0, & -d< z<0,\\ \displaystyle \frac{\varepsilon_0}{\varepsilon}E_0e^{-\kappa z}, & z>0. \end{array}    \right.
\end{equation}

Similarly, when a point charge is located outside the conductor, a substantial portion (whose size depends on the material properties of the conductor) of its electric flux enters the conductor. (For a perfect conductor, all flux from the point charge is attracted and intercepted by the conductor.) A more interesting question is: what  would  happen if a point charge $Q$ were placed {\it inside} the conductor  at distance $d$ from its surface? The na\"ive answer is that an exponentially small ($\propto e^{-\kappa d}$) amount of electric flux would reach the surface and escape into free space. If the distance $d$ is small ($d \ll \lambda$), one could expect that a substantial portion of the total flux escapes to the outside space. This na\"ive answer turns out to be wrong. As we demonstrate below, no net electric flux emerges from the conductor {\it independently} of the distance $d$, even when this distance is much less than the screening length $\lambda$. 

This result appears counterintuitive: although the electric field outside the conductor can be substantial locally, the total flux through the surface vanishes. We resolve this apparent paradox by analyzing the spatial structure of the field and its behavior at large distances.

The present description applies to conducting media with mobile charge carriers, including materials conventionally classified as metals and semiconductors. The screening parameter $\kappa$, determined by the thermodynamic response of the carrier density, can take values ranging from zero to infinity. The limit $\kappa\to 0$ describes insulating media, including semiconductors with vanishingly small carrier concentrations, while the limit $\kappa\to\infty$ corresponds to an ideal conductor. Thus, the model provides a continuous description spanning the entire range between these limiting cases.

The rest of the paper is organized as follows. Section II considers a point charge inside an imperfect conductor. Section III extends the analysis to multiple point charges. Section IV discusses the case of an infinite sheet of charge. Section V compares the result with the insulator case.
 
\begin{figure}[h]
\resizebox{.30\textwidth}{!}{\includegraphics{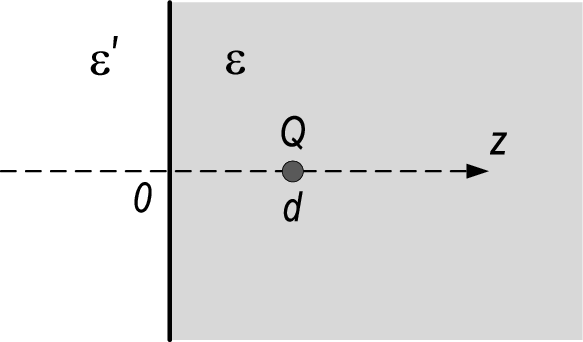}}
\caption{A point charge $Q$ inside an imperfect conductor. The conductor occupies $z>0$ and has dielectric permittivity $\varepsilon$; the insulating medium occupies $z<0$ and has dielectric permittivity $\varepsilon'$.}
\label{figure: point charge}
\end{figure}

\section{A point charge example}

 We assume that there is an insulator with dielectric permittivity $\varepsilon'$ on the other side of the surface of the conductor, see Fig.~\ref{figure: point charge}. The interface is planar and located at $z=0$, with the conductor occupying the $z>0$ half-space and the insulator occupying the $z<0$ half-space. The point charge $Q$ is located at $z=d$ and remains stationary while the mobile carriers reach thermodynamic equilibrium. Note that the same solution also applies to any slowly moving charge $Q$ (the quasistatic regime), when its position changes on a timescale that is long compared with the relaxation time required for the carriers to establish their equilibrium screening distribution. This relaxation time depends on the material and geometry and may be governed by Maxwell charge relaxation, diffusion, or ballistic propagation.
The presence of the Debye-H\"uckel term in the equation for the electric potential prevents one from using the standard technique of image charges. 
However, the point charge problem can be solved with the help of the Fourier transforms.  

In the Fourier representation, $\varphi({\bf r}) =\int \varphi({\bf q},z)e^{i{\bf q}\cdot {\bf r}_\parallel}{d^2 q}/{(2\pi)^2} $, with respect to the in-plane coordinates ${\bf r}_\parallel =(x,y)$, Eq.~(\ref{self-consistent Poisson equation linear}) reads
\bq
\label{image spatial dispersion Poisson Fourier}
\frac{\partial^2 \varphi({q},z)}{\partial z^2}  -  (q^2+\kappa^2) \varphi({q},z)=-\frac{Q}{\varepsilon}\delta(z-d), \hspace{0.4cm} z>0.
\ee

The Fourier transform eliminates the delta functions $\delta(x)\delta(y)$ in the charge density of the point charge but leaves the third delta function $\delta(z-d)$ in  Eq.~(\ref{image spatial dispersion Poisson Fourier}). Since all in-plane directions of the wave vector ${\bf q}=(q_x,q_y)$ are equivalent, the Fourier components of the potential depend only on the absolute value $q=|\bf q|$.

In the insulator, no charges are present, and Laplace's equation applies:
\bq
\label{image spatial dispersion Laplace Fourier}
\frac{\partial^2 \varphi({q},z)}{\partial z^2}  - q^2\varphi({q},z)=0, \hspace{0.4cm} z<0.
\ee

The solution of Eq.~(\ref{image spatial dispersion Laplace Fourier}) decaying away from the surface is
\bq
\label{image spatial dispersion solution medium}
 \varphi(q,z)=A e^{qz}, \hspace{0.4cm} z<0.
\ee
Because of the presence of the delta-function, the solution of Eq.~(\ref{image spatial dispersion Poisson Fourier})  must be written separately for $z<d$ and $z>d$:
\begin{align}
\label{image spatial dispersion solution vacuum}
&\varphi({q},z)=B e^{-kz} +C e^{kz},\hspace{0.4cm} 0<z<d,\\
\label{image spatial dispersion solution vacuum 1}
&\varphi({q},z)=D e^{-k(z-d)},\hspace{0.4cm} d<z,
\end{align}
where we introduced the notation $k=\sqrt{q^2+\kappa^2}$.

The boundary conditions  amount to the continuity of each Fourier component of the potential (ensuring continuity of the tangential electric field at any point on the surface) and the normal component of the displacement field.
This gives two equations for the four constants:
\begin{align}
\label{image spatial boundary 12}
&A=B+C,\\
&A\varepsilon' q  =-B\varepsilon k +C \varepsilon k.
\end{align}

The remaining two equations for the constants are determined by the delta-function term in the right-hand side of Eq.~(\ref{image spatial dispersion Poisson Fourier}): the  potential $\varphi({k},z)$ must be continuous at $z=d$,
\bq
\label{image spatial boundary 3}
B e^{-kd} +C e^{kd}=D,
\ee
while its derivative experiences a jump at $z=d$ whose magnitude is determined by the amount of charge:

\bq
\label{image spatial boundary 4}
-B k e^{-kd} +C k e^{kd}=-D k +\frac{Q}{\varepsilon}.
\ee
The solution of the system of Eqs.~(\ref{image spatial boundary 12})-(\ref{image spatial boundary 4}) gives $A =Qe^{-kd}/(\varepsilon k+\varepsilon' q)$, which determines the normal component of the electric field outside the conductor,
\bq
\label{image spatial solution}
E_z ({r}_\parallel,z<0)=-Q \int \frac{d^2q}{(2\pi)^2} e^{i{\bf q}\cdot {\bf r}_\parallel} \frac{q\, e^{-q|z|-kd}}{\varepsilon k +\varepsilon' q}.
\ee
The angular integral here can be expressed through the Bessel function,
\bq
\label{image spatial solution Bessel}
E_z ({r}_\parallel,z<0)=-\frac{Q}{2\pi} \int\limits_0^\infty  dq \, J_0 (q {r}_\parallel) \frac{q^2\, e^{-q|z|-kd}}{\varepsilon k +\varepsilon' q},
\ee
at a lateral distance ${r}_\parallel$ from the point charge.

Let us consider the most interesting (and counterintuitive) situation of the charge $Q$ located close to the surface at distances much smaller than the screening length $\kappa d \ll 1$. (This is a situation where one would expect the flux to have the highest opportunity to escape the conductor.)

Right at the surface, at the point closest to the charge, $z=0$, $r_\parallel =0$, the field is the strongest. There, the Bessel function has the value of unity:
\bq
\label{image spatial solution Bessel 1}
E_z (r_\parallel=0,z=0)=-\frac{Q}{2\pi} \int\limits_0^\infty  dq \,  \frac{q^2\, e^{-kd}}{\varepsilon k +\varepsilon' q}.
\ee

When $\kappa d \ll 1$, the integral in Eq.~(\ref{image spatial solution Bessel 1}) is determined by the values $q\sim 1/d $ that are much larger than $\kappa$ where the difference between $q$ and $k$ is small. After approximating $k\approx q$, the remaining integral in Eq.~(\ref{image spatial solution Bessel}) becomes elementary:
\bq
\label{image spatial solution Bessel r=0}
E_z (r_\parallel=0,z=0)\approx -\frac{Q}{2\pi (\varepsilon +\varepsilon')d^2},
\ee
which is the standard result of the image method applied to a point charge near an interface of two dielectric media. (The presence of conduction charges is unimportant in this limit).

\begin{figure}[h]
\resizebox{.35\textwidth}{!}{\includegraphics{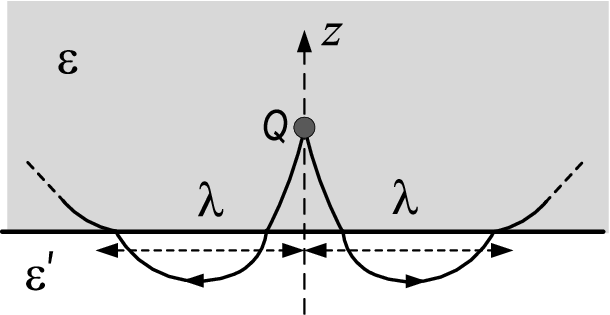}}
\caption{A schematic illustration of the field lines of a point charge: field lines escape from the conductor at lateral distances that are less than the screening length, $r_\parallel \lesssim \lambda$, and return to the conductor at larger distances $r_\parallel \gtrsim \lambda$. The situation of $\varepsilon'<\varepsilon$ is depicted, with the field lines having kinks at the interface in accordance with the continuity of the tangential electric field and the normal displacement field. }
\label{figure: field_lines}
\end{figure}

We see that the electric field (\ref{image spatial solution Bessel r=0}) outside the conductor is by no means small. It is not difficult to realize, however, that all escaping field lines must eventually {\it return} to the conductor so that the net electric flux through its surface is zero, see Fig.~\ref{figure: field_lines}:
\bq
\label{zero flux}
\int d^2 r_\parallel E_z (r_\parallel,z=0)=0.
\ee
This is most readily seen by integrating Eq.~(\ref{image spatial solution}) over the whole surface of the conductor and noting that $\int d^2r_\parallel e^{i{\bf q}\cdot {\bf r}_\parallel} =(2\pi)^2 \delta^2({\bf q})$. Since this delta-function is multiplied by the factor ${q}/(\varepsilon k +\varepsilon' q)$, which vanishes at $q\to 0$, the net flux must be zero. (We note that this is the exact result that is independent of the distance $d$.)

To confirm that the field lines indeed return to the conductor, consider what happens at large lateral distances $r_\parallel$ from the point charge, much greater than the screening length, such that $1/r_\parallel \ll \kappa \ll 1/d$. In this limit, convergence of the integral in Eq.~(\ref{image spatial solution Bessel}) is ensured by the oscillations of the Bessel function and the relevant wave vectors are $q\sim 1/r_\parallel \ll \kappa$, where $k\approx \kappa $. For small wave vectors, the expression (\ref{image spatial solution Bessel}) then becomes \cite{integral}:
\bq
\label{image spatial solution Bessel 2}
E_z ({r}_\parallel,z=0)=-\frac{Qe^{-\kappa d}}{2\pi \varepsilon \kappa}\int\limits_0^\infty  dq \, q^2 J_0 (q {r}_\parallel)=\frac{Qe^{-\kappa d}}{2\pi \varepsilon \kappa r_\parallel^3}.
\ee

\begin{figure}[h]
\resizebox{.45\textwidth}{!}{\includegraphics{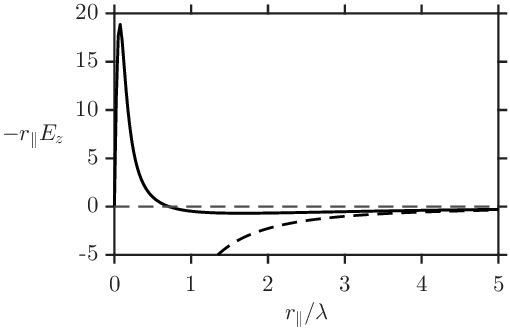}}
\caption{The normal component of the electric field at the surface of an imperfect conductor created by a point charge $Q$ located inside the  conductor at depth $d=0.1/\kappa$. For convenience, a direct representation $-r_\parallel E_z(r_\parallel,z=0) $ of the electric flux is plotted in units of $Q\times 10^{-3}/(2\pi \varepsilon  \kappa d^2)$ as a function of dimensionless distance $r_\parallel \kappa$ for  $\kappa d = 0.1$. The dielectric constants are set to be the same in the conductor and the outside (non-conducting) medium, $\varepsilon=\varepsilon'$. The electric field changes direction around $r_\parallel \sim \lambda$, such that the net flux is zero, $\int E_z(r_\parallel,z=0) r_\parallel dr=0$. The dashed line asymptote corresponds to Eq.~(\ref{image spatial solution Bessel 2}). For convenience, the radial density (up to the omitted factor $2\pi$) of the flux, $-r_\parallel E_z(r_\parallel,z=0)$ is plotted in units of the screening radius.}
\label{figure: figure_integral}
\end{figure}

The field at large distances indeed turns out to be {\it positive} (directed towards the conductor). 
The numerical integration of Eq.~(\ref{image spatial solution Bessel}) is illustrated in Fig.~\ref{figure: figure_integral}.

One can extend the analysis to a conductor of finite thickness $L$ and show that the conclusion that no net flux escapes the conductor still holds. The above method also works in this case, with four (rather than three) regions of $z$ to consider. The calculations are similar to the above (though slightly longer) and yield, for the Fourier harmonic,
\begin{align}
\label{point image slab}
E_z ({q},z<0)=&-Qqe^{-q|z|} \nonumber\\ & \times
\frac{ (\varepsilon k +\varepsilon' q) e^{k(L-d)} +(\varepsilon k -\varepsilon' q) e^{-k(L-d)}}{(\varepsilon k +\varepsilon' q)^2 e^{kL} -(\varepsilon k -\varepsilon' q)^2 e^{-kL}}.
\end{align}
The result (\ref{point image slab}) has the same property as the solution (\ref{image spatial solution}) for the charge near a single surface, namely, it has $E_z ({q}=0,z)=0$, meaning that the net flux through the surface (in fact, through any plane $z<0$) is zero.

\section{Superposition of fields of multiple charges}

\begin{figure}[h]
\resizebox{.25\textwidth}{!}{\includegraphics{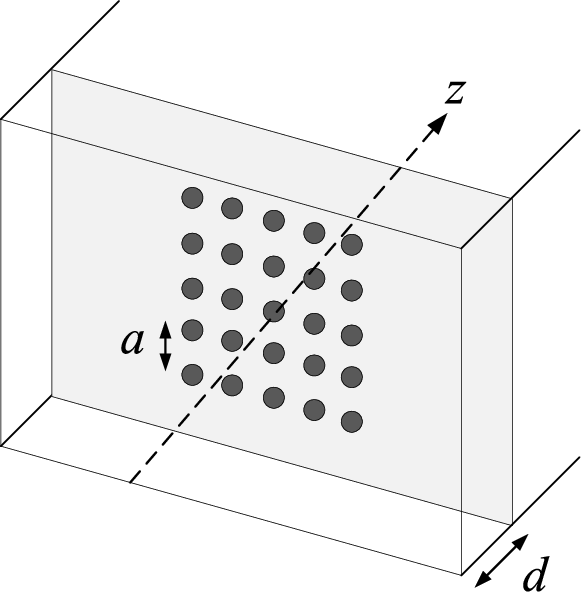}}
\caption{A $(2N-1)\times(2N-1)$ grid of point charges $Q$ spaced with distance $a$ and located inside the  conductor at depth $d$ inside the conductor. The case of the $5 \times 5$ grid is shown.}
\label{figure: grid}
\end{figure}

To further illustrate the cancellation of flux, it is instructive to consider the field produced by a square grid of  point charges $Q$ located at vertices of a $(2N-1)\times(2N-1)$ square grid with spacing $a$, as shown in Fig.~\ref{figure: grid}. The grid is placed at depth $d$ into an imperfect conductor. The total electric field created by this grid at a point on the surface directly opposite  the central charge is given by the sum:
\bq
\label{grid of charges}
-  E_z = \frac{Q}{2\pi}\sum_{n,m}  \int\limits_0^\infty  dq \, J_0 (q {r}_{nm}) \frac{q^2\, e^{-q|z|-kd}}{\varepsilon k +\varepsilon' q},
\ee
where $r_{nm} = a\sqrt{n^2+m^2}$ and each of the sums is taken from $n,m=-N+1$ to $N-1$.

\begin{figure}[h]
\resizebox{.45\textwidth}{!}{\includegraphics{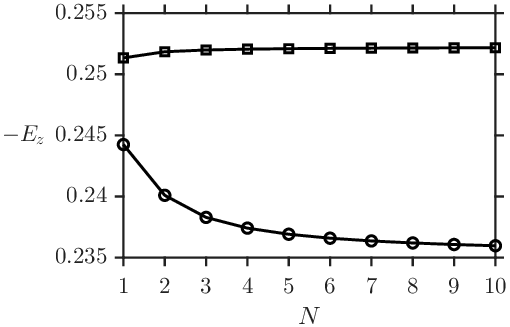}}
\caption{Circles show the normal component of the electric field at a surface of an imperfect conductor produced by an $(2N-1)\times(2N-1)$ grid of  point charges $Q$ spaced with $a$ and located inside the  conductor at depth $d=0.1a$. The electric field is plotted in units of $Q/(2\pi \varepsilon'  d^2)$. We use $\kappa a=1$ and $\varepsilon/\varepsilon' =3$. Squares show the corresponding electric field for the same grid inside an insulator ($\kappa=0$). In the insulator case, the superposition of the field of various charges in the grid enhances the total field as $N$ increases, whereas in the conductor case, the field is suppressed with increasing $N$.}
\label{figure: grid of charges}
\end{figure}

 As illustrated in Fig.~\ref{figure: grid of charges}, increasing the number of charges in the grid results in decreasing of the total electric field produced near the center of the grid with the number $N$. This is the direct result of the fields of the center charge and the rest of the grid producing fields of opposite directions. This is rather unexpected since more charges could be expected to produce stronger fields. 
Fig.~\ref{figure: grid of charges} further contrasts this situation with the same grid of charges positioned inside a dielectric material where all charges produce fields in the same direction, such that the total field increases with $N$. (The field in this case is obtained from the same Eq.~(\ref{grid of charges}) with $k\to q$.)

\section{Modified Debye-H\"uckel equation}

From the superposition principle, it now follows that no finite number of point charges inside the conductor can generate a non-zero net flux through its surfaces. 
One would be tempted to extend this conclusion to an infinite number of point charges. Na\"ively, a sheet charge can be represented by a collection of small but densely positioned point charges. Such a picture, however, would be clearly problematic. Because the sheet has an infinite total charge, the situation here is qualitatively different from a collection of any finite number of point charges. Indeed, field lines of a sheet charge, by symmetry, have nowhere to go but perpendicularly to the surface of the conducting slab.  (For any finite collection of point charges, the field lines can escape to infinite distances along the surface of the slab.) Since the conducting slab remains globally uncharged, Gauss's law predicts that a nonzero net electric-field flux escapes through its two surfaces. On the other hand, Eq.~(\ref{point image slab}) clearly does not have a non-zero uniform Fourier harmonic, $E_z ({q}=0,z)$, which corresponds to the net flux through the plane $z<0$.

This discrepancy arises because  the Debye-H\"uckel equation (\ref{self-consistent Poisson equation linear}) implicitly assumes that there is no net change to the chemical potentials of the plasma particles. We now show how this equation is to be modified to account for such changes.

Assume that the  chemical potentials are changed  by (position-independent) values $\delta \zeta_\alpha$, resulting in additional changes to 
the particles' concentrations, $n_\alpha (\zeta_\alpha + \delta \zeta_\alpha - q_\alpha \varphi) - n_\alpha (\zeta_\alpha) \approx ( \delta \zeta_\alpha - q_\alpha \varphi) \, \partial n_\alpha/\partial \zeta_\alpha$. The change of the total number of particles of each type $\alpha$ in the entire conductor must be zero. This gives,
 \bq
 \label{Debye correction}
 \delta \zeta_\alpha =\frac{q_\alpha}{V} \int d^3r\, \varphi,
 \ee
 where the integral extends over the entire volume of the conductor. 
 
 As a result, Eq.~(\ref{self-consistent Poisson equation}) changes to
\begin{equation}
\label{self-consistent Poisson equation corrected}
\nabla^2 \varphi -\kappa ^2 \left(\varphi -\frac{1}{V} \int d^3r\, \varphi\right) =-\frac{\rho}{\varepsilon}.
\end{equation}

For charges $\rho$ residing inside the slab, it is convenient to introduce the potential averaged over the lateral coordinates, which amounts to the zeroth Fourier harmonic of the potential,
\bq
\varphi_0(z)=\frac{1}{A}
 \int d^2r_\parallel \, \varphi ({\bf r}_\parallel,z),
 \ee
 where $A$ is the area of the slab (which may be taken to infinity at the end of calculations).
 
 The remainder of the potential,
 \bq
\widetilde \varphi =\varphi -\varphi_0.
 \ee
 satisfies the same Debye-H\"uckel equation (\ref{self-consistent Poisson equation linear}) as before and accounts for non-uniform Fourier components of the potential. Its solution, therefore, is a simple superposition of the point-charge solutions already obtained above (see also the example below).
 
 The zeroth component obeys the equation,
\bq
\frac{d^2 \varphi_0(z)}{dz^2}-\kappa^2 \left(\varphi_0(z) -\frac{1}{L} \int_0^L dz'\, \varphi_0(z') \right) =-\frac{\rho(z)}{\varepsilon},
 \ee
 where $\rho(z)=A^{-1}\int d^2r_\parallel \rho({\bf r}_\parallel, z)$ is the area-averaged density of external charges.

This equation can be solved quite generally. We assume that a different conductor with the screening parameter $\kappa'$ and dielectric permittivity $\varepsilon'$ fills up the rest of the space, at $z<0$ and $z>L$. (To obtain the solution for a dielectric or vacuum, it will be sufficient to simply set $\kappa'\to 0$  in the final formulas.) Because the outside conductors have infinite extent along the $z$-axis, the chemical potentials in those conductors experience no changes and the electric potential there is described by the standard equation,
\bq
\frac{d^2\varphi_0}{dz^2}  -\kappa'^2\varphi_0 =0.
\ee
Correspondingly, we can write
\bq
\label{solution region 1}
 \varphi_0(z)=C e^{\kappa'z},
\ee
for $z<0$ and, similarly,
\bq
\label{solution region 3}
 \varphi_0(z)=D e^{-\kappa'(z-L)},
\ee
for $z>L$.
Inside the slab, $0<z<L$, the solution can be written in the form,
\bq
\label{solution region 2}
 \varphi_0(z)=\langle \varphi_0 \rangle +A e^{-\kappa z} +B e^{\kappa z} +\frac{1}{2\varepsilon \kappa}\int_0^L dz'\, e^{-\kappa |z-z'|}\rho(z'),
\ee
where $\langle \varphi_0 \rangle =L^{-1} \int_0^L dz\, \varphi_0(z) $ is the average value of the potential across the slab. The latter condition fixes one relation between $A$ and $B$: 
\begin{align}
\label{boundary conditions0}
&A(1-e^{-\kappa L}) + B(e^{\kappa L}-1) \nonumber\\ &+\frac{1}{2\varepsilon \kappa}\int_0^L dz\, (2-e^{-\kappa L} - e^{-\kappa (L-z)})\rho(z)=0.
\end{align}
The other conditions are given by the usual continuity of the potential and the displacement field at both surfaces of the slab.
\begin{align}\label{boundary conditions1}
& C=\langle \varphi_0 \rangle + A+B+\frac{1}{2\varepsilon \kappa}\int_0^L dz\, e^{-\kappa z} \rho(z),  \\
\label{boundary conditions2}
  & C\varepsilon'\kappa'=-A\varepsilon \kappa +B\varepsilon \kappa +\frac{1}{2}\int_0^L dz\, e^{-\kappa z} \rho(z), \\
  \label{boundary conditions3}
  &  D = \langle \varphi_0 \rangle + Ae^{-\kappa L}+Be^{\kappa L}+\frac{1}{2\varepsilon \kappa}\int_0^L dz\, e^{-\kappa (L-z)} \rho(z),\\
  \label{boundary conditions4}
  & D \varepsilon'\kappa' = A \varepsilon \kappa e^{-\kappa L}- B\varepsilon\kappa e^{\kappa L}+\frac{1}{2}\int_0^L dz\, e^{-\kappa (L-z)} \rho(z).
\end{align}

Solving Eqs.~(\ref{boundary conditions0})-(\ref{boundary conditions4}) is somewhat cumbersome but straightforward. The electric field at the surface $z=0$ just outside the conductor is given by (where it is set that $\kappa' =0$):
\begin{align}
\label{result for flat}
-E_z(z=&0-)\equiv  C\kappa' = \frac{1}{2\varepsilon'}\int_0^L dz\, \rho(z) \nonumber\\
&+\frac{\kappa'\int_0^L dz\, \sinh{[\kappa (L/2-z)]}\rho(z)}{2(\varepsilon \kappa \cosh{[\kappa L/2]}+\varepsilon' \kappa' \sinh{[\kappa L/2]})}.
\end{align}

This result is in agreement with Gauss's law. Note that since the function $\sinh{[\kappa (L/2-z)]}$ is odd about the central plane of the slab, $z=L/2$, the second term in Eq.~(\ref{result for flat}) is zero for any charge density $\rho(z)$ that is symmetric about that plane. The flux of the displacement field $\varepsilon' E $ through each surface (per unit area) of the slab is equal to one half of the total charge $\int_0^L dz\rho(z)$ inside it, which means that exactly one half of  the flux produced by that charge  through each surface of the slab, as prescribed by Gauss's law. Interestingly, in the limit where the conductor is surrounded by a non-conducting medium (or vacuum), $\kappa'\to 0$, the same result holds  regardless of the specifics of the charge  distribution $\rho(z)$. Even if the charge predominantly resides close to the surface $z=0$ (or $z=L$), the total flux through each surface is exactly the same. 
 
 \section{Connection to the insulator case}

 This universality of the total escaping flux, regardless of the depth of the conducting slab, should be contrasted with the behavior of insulators where the limits $q\to 0$ and $L\to \infty$ do not commute. Note that in the situation of an insulating slab  ($\kappa =0$), there is no need for a special treatment of the $q=0$ contribution, as all harmonics can be gleaned directly from Eq.~(\ref{point image slab}), as any distribution of charges is  properly represented by a superposition of  point charges. Setting $k=q$ in Eq.~(\ref{point image slab}), we obtain:
  \begin{align}
\label{result for flat insulator}
-E_z(z=0-) = Q \frac{ (\varepsilon+\varepsilon' ) e^{q(L-d)} +(\varepsilon  -\varepsilon' ) e^{-q(L-d)}}{(\varepsilon  +\varepsilon' )^2 e^{qL} -(\varepsilon  -\varepsilon' )^2 e^{-qL}}.
\end{align}
When the limit of an infinitely thick slab is taken first, $L\to \infty$, the electric field is
\begin{align}
\label{result for flat insulator 1}
-E_z(z=0-) = \frac{ Q e^{-qd} }{\varepsilon  +\varepsilon'}.
\end{align}
Correspondingly, the fraction of the total produced flux (equal to $Q$) of the displacement field $D$ crossing the surface (as determined by the $q=0$ value) is $\varepsilon'/(\varepsilon  +\varepsilon')$ \cite{D}. This corresponds to the textbook situation of a point charge near  the surface of a semi-infinite insulator, see Eq.~(\ref{image spatial solution Bessel r=0}). 

On the other hand, if the limit of $q\to 0$ is taken first, the fraction of the flux crossing one surface of the insulator slab is $1/2$ and is the same as in the situation of an imperfect conductor.

\section{Conclusions}

In this paper, we have shown that a finite charge placed inside an imperfect conductor does not produce net electric flux through its surface, despite generating a nonzero external field. This result follows from the fact that the field lines that emerge from the conductor at shorter lateral distances return to it at larger distances, and it holds regardless of the screening length.  In contrast, an infinite charge distribution, such as a sheet charge, requires a modification of the Debye–H\"uckel framework to account for the global constraint on the number of particles and produces a nonzero flux. 

\section{Acknowledgments}

Useful discussions with Tugdual LeBohec and Mikhail Raikh are gratefully acknowledged.


\begin{references}
\bibitem{kinetic} More accurately, the ``kinetic'' energy includes other types of energy not associated with the potential $\varphi$, such as energy of the particle's interaction with the crystal lattice.
\bibitem{D} The displacement field ${\bf D} =\varepsilon {\bf E}$ is a slightly more convenient quantity to quantify  flux since the flux of the displacement field (unlike the electric field) is not modified by the bound surface charges.
\end{references}
\end{document}